\documentclass[%
 aps, prab, reprint, superscriptaddress,
]{revtex4-2}
\usepackage[colorlinks,linkcolor=blue,urlcolor=blue,citecolor=blue]{hyperref}
\usepackage{graphicx}
\usepackage{dcolumn}
\usepackage{amsmath}
\usepackage{bm}
\usepackage[percent]{overpic}
\usepackage{soul}
\usepackage{xcolor} 
\begin{document}

\title{Mode-locked hard x-ray pulse trains via energy-selective amplification in a self-seeded free-electron laser}

\author{Xiaodan Liu}
\affiliation{Hunan Provincial Key Laboratory of High-Energy Scale Physics and Applications, School of Physics and Electronics, Hunan University, Changsha 410082, China}
\affiliation{Shanghai Advanced Research Institute, Chinese Academy of Sciences, Shanghai 201210, China}
\author{Hanxiang Yang}
\affiliation{Shanghai Advanced Research Institute, Chinese Academy of Sciences, Shanghai 201210, China}
\author{Nanshun Huang}
\affiliation{Shanghai Advanced Research Institute, Chinese Academy of Sciences, Shanghai 201210, China}
\author{Haiyang Li}
\affiliation{
Shanghai Institute of Applied Physics, Chinese Academy of Sciences, Shanghai 201800, China}
\affiliation{
University of Chinese Academy of Sciences, Beijing 101408, China}
\author{Kai Li}
\affiliation{Shanghai Advanced Research Institute, Chinese Academy of Sciences, Shanghai 201210, China}
\author{Guanglei Wang}
\thanks{wangguanglei@sari.ac.cn}
\affiliation{Shanghai Advanced Research Institute, Chinese Academy of Sciences, Shanghai 201210, China}

\author{Eduard Prat}
\affiliation{Paul Scherrer Institut, CH-5232 Villigen PSI, Switzerland}
\author{Sven Reiche}
\affiliation{Paul Scherrer Institut, CH-5232 Villigen PSI, Switzerland}
\author{Jinqing Yu}
\thanks{jinqing.yu@hnu.edu.cn} 
\affiliation{Hunan Provincial Key Laboratory of High-Energy Scale Physics and Applications, School of Physics and Electronics, Hunan University, Changsha 410082, China}
\author{Haixiao Deng}
\thanks{denghx@sari.ac.cn} 
\affiliation{Shanghai Advanced Research Institute, Chinese Academy of Sciences, Shanghai 201210, China}

\date{\today}
\begin{abstract}
We propose a scheme for generating mode-locked
hard x-ray pulse trains through energy-selective amplification
in a self-seeded free-electron laser (FEL).
Periodic energy modulation after the first undulator exploits the energy dependence of the FEL resonance to selectively amplify a common narrowband x-ray seed in regularly spaced electron slices.
Three-dimensional time-dependent simulations based on the electron beam parameters of the Shanghai high repetition rate XFEL and extreme light facility yield pulse trains near 12.4 keV, with the strongest pulse reaching a peak power of 8.0 GW and a full width at half maximum of 172 as. The resulting pulse train exhibits a mean pulse spacing of 2.68 fs and a well-resolved frequency-comb structure with a mean spectral line spacing of 1.552 eV. 
The nearly constant phase differences between adjacent
spectral modes provide further evidence for mode locking. 
Statistical analysis reveals reproducible spectral structures and temporal periodicity despite substantial seed power fluctuations.
The proposed scheme offers an alternative route toward high-power hard x-ray frequency combs at
FEL facilities with self-seeding configurations, opening new opportunities for coherent x-ray spectroscopy and attosecond science.

\end{abstract}

\maketitle

\section{\label{sec1}Introduction}

X-ray free-electron lasers (XFELs) provide intense, tunable, ultrashort radiation for investigating atomic structure and electronic dynamics \cite{2016Physicspellegrini,2007ReviewHuang,2007OperationAckermann,2010X-RayMcNeil,2010FirstEmma,2012CompactIshikawa,2021FeaturesHuang}. Manipulation of the electron beam longitudinal phase space provides a means of tailoring the temporal and spectral properties of XFEL radiation \cite{2014BeamHemsing,2016OpticalMarinelli,2020DemonstrationPrat}. Of particular interest is the generation of mode-locked radiation, characterized by a periodic train of ultrashort pulses in the time domain and a frequency comb composed of equally spaced, phase-locked modes in the frequency domain. Such radiation offers opportunities for coherent x-ray spectroscopy and studies of ultrafast electronic dynamics \cite{2020TrackingWituschek,2022PerfectReiche,2023AttosecondMaroju}. Extending frequency-comb generation to hard x-ray wavelengths offers access to inner-shell transitions and element-specific dynamics in complex materials.

Several approaches to generating x-ray pulse trains have been developed in FELs. In enhanced self-amplified spontaneous emission (ESASE), laser-induced energy modulation is converted into a train of current spikes by a dispersive section \cite{2005MethodZholents,2005ObtainingZholents}, enabling controllable soft x-ray pulse trains \cite{2021ControllableDuris,2026StudiesReiche}. To establish phase relations among longitudinal modes, periodic electron delays between undulator sections can be used to select discrete modes, which are then coupled through energy modulation at the mode spacing \cite{2008ModeThompson}. Periodic current modulation provides an alternative gain modulation mechanism that can improve spectral brightness and pulse train purity \cite{2011widekru}. Related proposals include few-cycle x-ray pulse generation using a mode-locked afterburner \cite{2013Few-CycleDunning} and two-color attosecond pulse trains through electron orbit control \cite{2025OrbitTu}. Recently, mode-locked self-amplified spontaneous emission (SASE) has been experimentally demonstrated at soft x-ray energies using laser-induced energy modulation and periodic electron delays \cite{2025DemonstrationHu}, representing an important step toward extending FEL mode locking to shorter wavelengths.

External seeding provides another route to coherent pulse trains by transferring the coherence of an optical laser to its high harmonics. Schemes based on echo-enabled harmonic generation have been proposed for attosecond pulse train generation \cite{2012GeneratingFeng,Ni2026}. Attosecond waveform synthesis has also been experimentally demonstrated through control of the amplitudes and relative phases of coherent harmonics \cite{2020AttosecondMaroju}. Such control provides a means of tailoring the temporal waveform beyond the generation of a periodic intensity envelope. Extension of external seeding to hard x-ray wavelengths, however, requires large harmonic upconversion factors and places stringent demands on the electron beam and seeding configuration. 
Hard x-ray frequency-comb generation has also been theoretically investigated through active mode locking in a cavity-based FEL, combining optical feedback with periodic energy modulation \cite{2026SpectralHuang,2026TowardsLi}. Related cavity-based approaches exploit periodic energy modulation for coherent pulse shaping \cite{zhang2025}.
These developments motivate complementary approaches that exploit the coherence of an x-ray seed generated within the FEL itself.
\begin{figure*}[tb]
\includegraphics[width=0.8\textwidth]{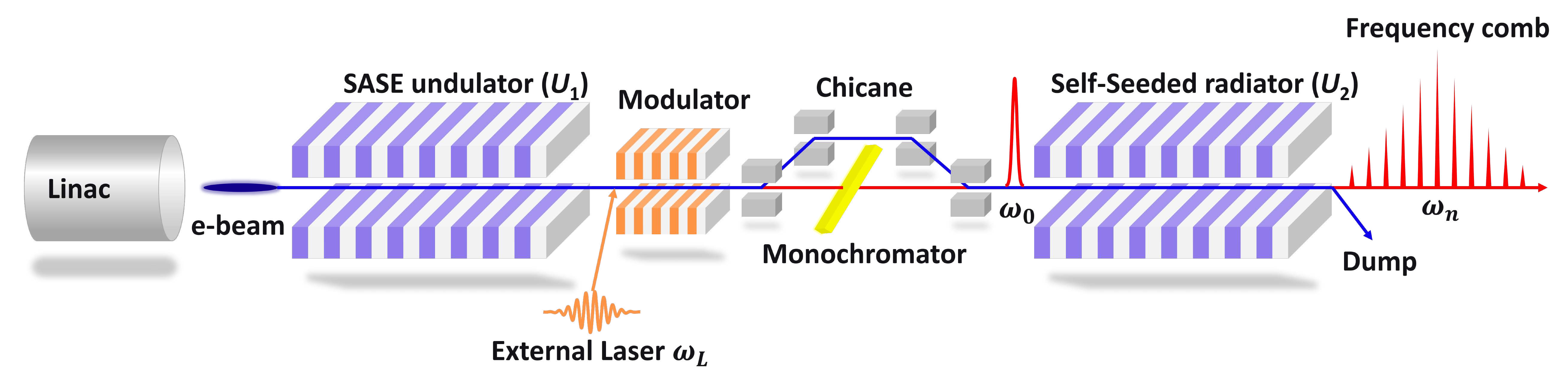}
\caption{\label{fig:layout} 
Schematic of the proposed self-seeded FEL configuration for hard x-ray pulse train generation through energy-selective amplification.
The upstream undulator $U_1$ generates SASE radiation, which is filtered by the crystal to provide a narrowband seed centered at $\omega_0$.
In the modulator, an external laser of angular frequency
$\omega_L$ imposes periodic energy modulation on the electron beam.
The magnetic chicane controls electron timing and washes
out upstream x-ray microbunching.
Its longitudinal dispersion also converts part of the
energy modulation into a weak periodic current modulation.
The downstream radiator $U_2$ selectively amplifies the seed using resonant electron slices, generating a frequency comb with spectral modes $\omega_n$.
}
\end{figure*}

Crystal self-seeding produces a narrowband x-ray
field from upstream SASE radiation \cite{2011novel1Geloni,2012DemonstrationAmann,2012TimeLindberg}. 
A previously proposed self-seeded scheme for mode locking
exploits periodic current spikes generated through energy
modulation and subsequent dispersion to selectively amplify
a narrowband seed \cite{2012ModeXiang}.
However, introducing energy modulation upstream of the first undulator couples the beam manipulation to the seed generation process. This motivates an alternative approach that separates the generation of the SASE radiation used for self-seeding from periodic gain control by exploiting the energy dependence of the FEL resonance.


In this paper, we investigate a self-seeded configuration in which the laser modulator is placed between $U_1$ and the self-seeding chicane. The imposed energy modulation directly introduces a periodic resonance detuning along the electron bunch, allowing the final radiator to selectively amplify the narrowband seed in regularly spaced resonant slices. Adjustment of the undulator parameter accounts for the changing resonant energy encountered as radiation slips through the modulated electron beam. Using three-dimensional time-dependent simulations based on the Shanghai high repetition rate XFEL and extreme light facility (SHINE) \cite{2017SCLFZhu}, we investigate the amplification mechanism, the resulting temporal and spectral structures, and their sensitivity to initial electron shot noise. 
This approach provides an alternative route to hard x-ray mode locking and lays the groundwork for high-power hard x-ray frequency combs at FEL facilities with self-seeding configurations.
\begin{figure}[tb]
\includegraphics[width=\linewidth]{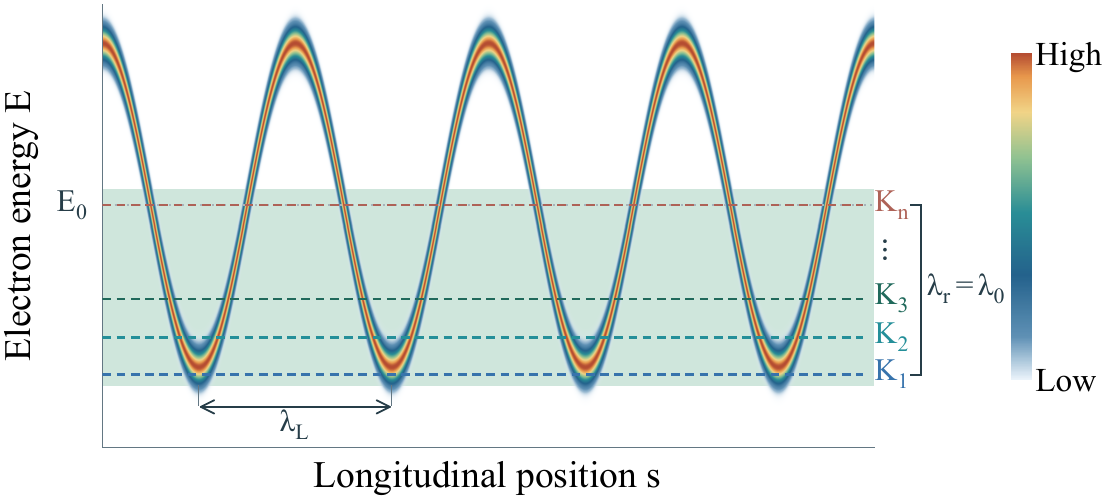}
\caption{\label{fig:selective}
Principle of energy-selective amplification in $U_2$. The color indicates the electron phase space density in the $(s,E)$ plane. The dotted horizontal line marks the mean beam energy $E_0$. The colored dashed lines indicate the resonant electron energies associated with different radiator settings $K_1$, $K_2$, $K_3$, $\ldots$, $K_n$, all corresponding to the same resonant wavelength $\lambda_r=\lambda_0$. The shaded band indicates the effective resonance acceptance for the initial setting. The discrete $K$ values are illustrative. The double-headed arrow marks the separation between adjacent energy minima, equal to the wavelength $\lambda_L$ of the modulation laser.}
\end{figure}

\section{\label{sec2}Physical mechanism}
Figure~\ref{fig:layout} shows the modeled configuration, consisting of an upstream undulator $U_1$, a laser modulator, a crystal monochromator within a magnetic chicane and a downstream radiator $U_2$. 
The SASE radiation generated in $U_1$ is spectrally
filtered by the crystal through forward Bragg diffraction,
producing a narrowband wake centered at the x-ray seed
wavelength $\lambda_0$.
The wake trails the main SASE pulse on a timescale of tens of femtoseconds \cite{2012TimeLindberg}.
Meanwhile, a Ti:sapphire laser pulse of wavelength  $\lambda_L$ interacts with the electron beam in the modulator and imposes a periodic modulation on the slice mean energy,
\begin{equation}
\label{eq:energy_modulation}
E(s)=\overline{E}(s)+\Delta E_m\cos(k_Ls+\phi_L),
\end{equation}
where $s$ is the longitudinal position within the bunch, $\overline{E}(s)$ is the unmodulated slice mean energy, $\Delta E_m$ is the peak modulation amplitude, $k_L=\frac{2\pi}{\lambda_L}$, and $\phi_L$ is the modulation phase. 
The chicane directs the electrons around the crystal, washes out upstream electron microbunching at the x-ray wavelength, and adjusts their arrival time relative to the seed wake. The delay is set to ensure temporal overlap between the electron beam and the seed wake at the entrance to $U_2$, accounting for the relative slippage accumulated in the modulator. The longitudinal dispersion $R_{56}$ also converts part of the imposed energy modulation into periodic current modulation.
The conversion strength is characterized by $A=k_L|R_{56}|\frac{\Delta E_m}{E_0}$, where $E_0$ is the mean beam energy. For a locally uniform current profile and negligible uncorrelated energy spread, the magnitude of the bunching factor at the laser wavelength is given by $|b_1|=|J_1(A)|$, where $J_1$ is the first-order Bessel function of the first kind. In the weak-conversion regime $A\ll1$, this reduces to $|b_1|\approx \frac{A}{2}$ \cite{2014BeamHemsing}.
Unlike schemes that exploit strong energy-to-density conversion in the self-seeding chicane to generate pronounced current peaks \cite{2012ModeXiang}, the present scheme produces only weak periodic current modulation. Consequently, the electron beam enters $U_2$ while largely preserving its imposed periodic energy modulation.

The amplification process in $U_2$ is illustrated in Fig.~\ref{fig:selective}. For a planar undulator, the on-axis resonance condition \cite{2007ReviewHuang} is
\begin{equation}
\label{eq:resonance}
\lambda_r=\frac{\lambda_u}{2\gamma^2}\left(1+\frac{K^2}{2}\right),
\end{equation}
where $\lambda_u$ is the undulator period, $\gamma$ is the electron Lorentz factor, and $K$ is the undulator parameter. For a fixed seed wavelength $\lambda_0$, the initial setting $K_1$ brings the low-energy regions around the modulation minima into resonance. If the effective resonance acceptance encompasses each minimum while excluding the intervening maxima, a single continuous gain region is selected per period. In contrast, an acceptance band centered on an intermediate energy can intersect the modulation twice per period. Within the selected regions, the seed drives microbunching at the x-ray wavelength, whereas the intervening detuned slices contribute less to amplification.

As radiation propagates through $U_2$, it slips forward relative to the electron bunch and encounters slices with different mean energies. Adjusting $K$ along the radiator can maintain approximate resonance with these successive slices. In addition to compensating for electron energy loss, as in conventional tapering, the adjustment accounts for the changing detuning associated with radiation slippage across the imposed energy modulation \cite{2006SaldinChirp,2020SuperradiantDuris}. This sustains the amplification as the radiation slips
across the energy-modulated electron bunch.
In analogy with active mode locking in a seeded FEL
\cite{2012ModeXiang}, periodic modulation of the seed
amplitude through energy-selective amplification
gives rise to a frequency comb with spectral modes
ideally located at
\begin{equation}
    \label{eq:spectral_modes}
    \omega_n = \omega_0 + n\omega_L,
\end{equation}
where $\omega_0$ and $\omega_L$ are the angular
frequencies corresponding to $\lambda_0$ and
$\lambda_L$, respectively, and $n$ is an integer.
The spectral line spacing in photon energy is
$\hbar\omega_L$, and the pulse spacing equals the
modulation laser period $T_L$.
The common narrowband seed provides the phase
reference for mode locking.

\section{\label{sec3}Numerical simulations}
The proposed scheme is investigated for FEL-I, the hard x-ray beamline of SHINE. SHINE is designed around an 8 GeV superconducting linac operating in continuous-wave mode, with an electron bunch repetition rate of up to 1 MHz \cite{2017SCLFZhu,2023StatusLiu}. FEL-I covers a design photon energy range of 3--15 keV and supports SASE and self-seeding operation. Its planar undulators have a period of 26 mm and a magnetic length of 4 m per module.

The SHINE main linac operates at 1.3 GHz \cite{2019MultiBeamYan,2025Ultra-high-qualityChen}, with a 3.9 GHz harmonic RF section for longitudinal phase space linearization \cite{2026DevelopmentChen}. 
The electron distribution used in this study is obtained from start-to-end beam dynamics simulations. The injector is modeled with ASTRA \cite{2003RecentPortland}, while the downstream linac and transport sections are tracked with ELEGANT \cite{2001SimpleBorland}. The calculations include injector space charge, longitudinal space charge, coherent synchrotron radiation, and wakefields in the relevant beamline elements. The RF settings and compression parameters are adjusted to obtain a high current beam while limiting the growth of slice emittance and uncorrelated energy spread. 

\begin{figure}[t]
    \centering
    \includegraphics[width=0.8\linewidth]{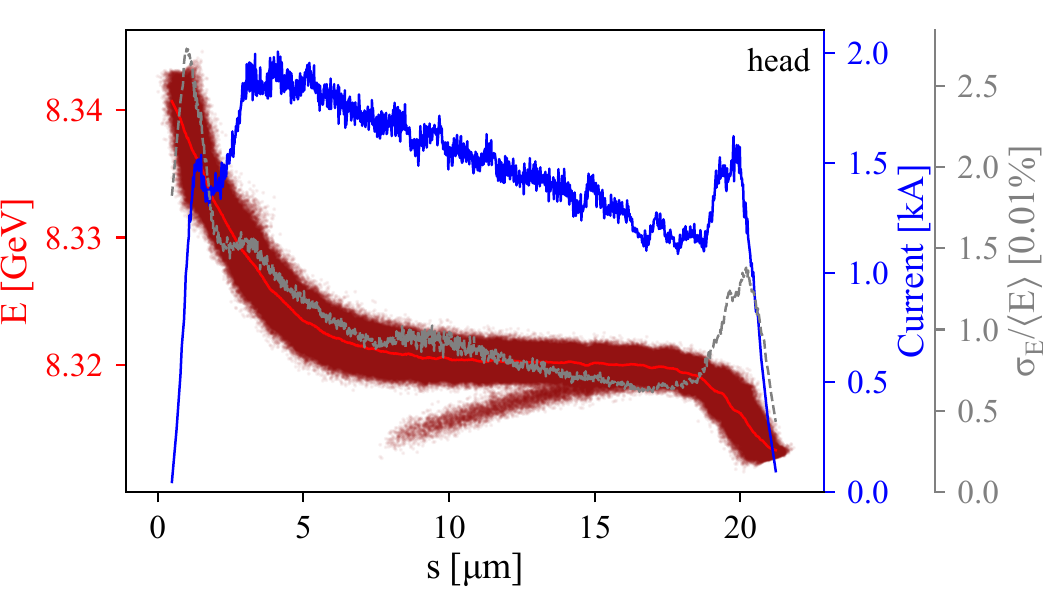}
    \caption{Longitudinal phase space distribution, current profile, and relative slice energy spread of the electron bunch at the entrance to $U_1$. The bunch head is on the right.}
    \label{fig:beam}
\end{figure}

Figure~\ref{fig:beam} shows the longitudinal phase space of the reference beam delivered to the undulator line. The bunch has a charge of 100 pC, a mean energy
$E_0=8.32$ GeV, and a peak current of approximately 2 kA. The normalized emittance is approximately 0.4 mm$\cdot$mrad, and the initial relative slice energy spread is of order $10^{-4}$. The simulated current profile, correlated energy variation, and slice properties are retained in the subsequent FEL calculations, performed with GENESIS 1.3 \cite{1999GenesisReiche}. 
The main simulation parameters are summarized in Table~\ref{table1}.

\begin{table}
\caption{\label{table1}Main electron beam, undulator, self-seeding, and laser modulation parameters used in the simulations.}
\begin{ruledtabular}
\begin{tabular}{lcc}
Parameters	&Value	&Unit\\ \hline
Beam energy &8.32		&GeV\\
Relative slice energy spread 	&0.01     	&\%\\
Normalized emittance  	&0.4	        &mm$\cdot$mrad\\
Bunch charge			&100	    &pC\\
Peak current &2000	    &A\\
Undulator module length & 4  &m\\
Undulator period length& 26  &mm\\
Chicane dispersion $|R_{56}|$ & 30  &$\mu$m\\
Number of modules in $U_1$ &16& \\
Number of modules in $U_2$ &18& \\
Radiation wavelength &0.1&nm\\
Diamond crystal thickness &100&$\mu$m\\
Crystal reflection &(004)& \\
Number of modulator periods &10& \\
Modulation laser wavelength   &800	    &nm\\  
Peak energy modulation amplitude    &8.8	    &MeV\\  
\end{tabular}
\end{ruledtabular}
\end{table}

\begin{figure}[t]
    \centering

    \begin{overpic}[width=0.73\linewidth]{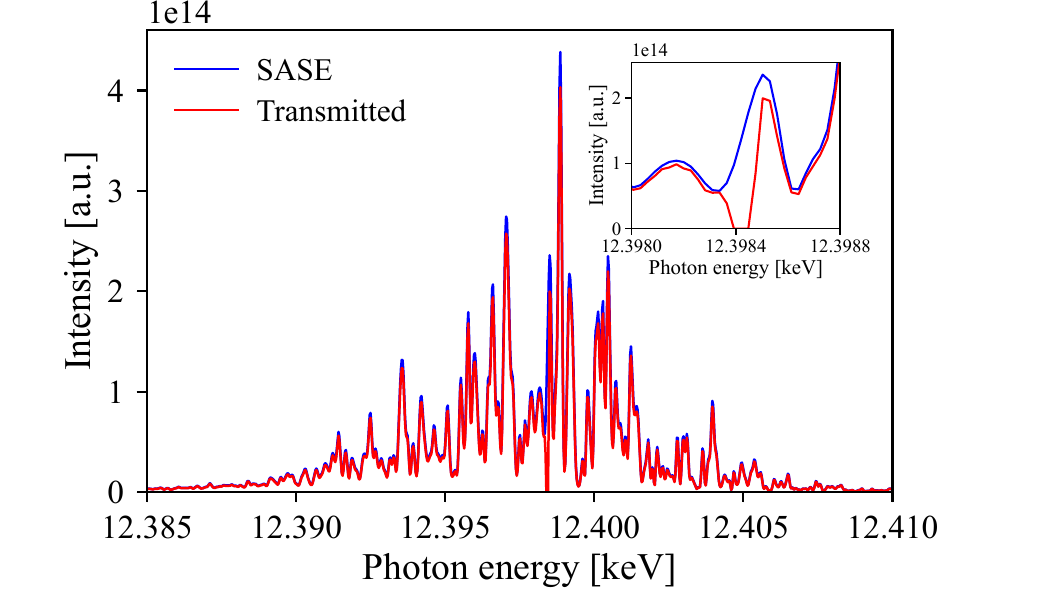}
        \put(0,54){\textbf{(a)}}
    \end{overpic}

    \vspace{0mm}

    \begin{overpic}[width=0.73\linewidth]{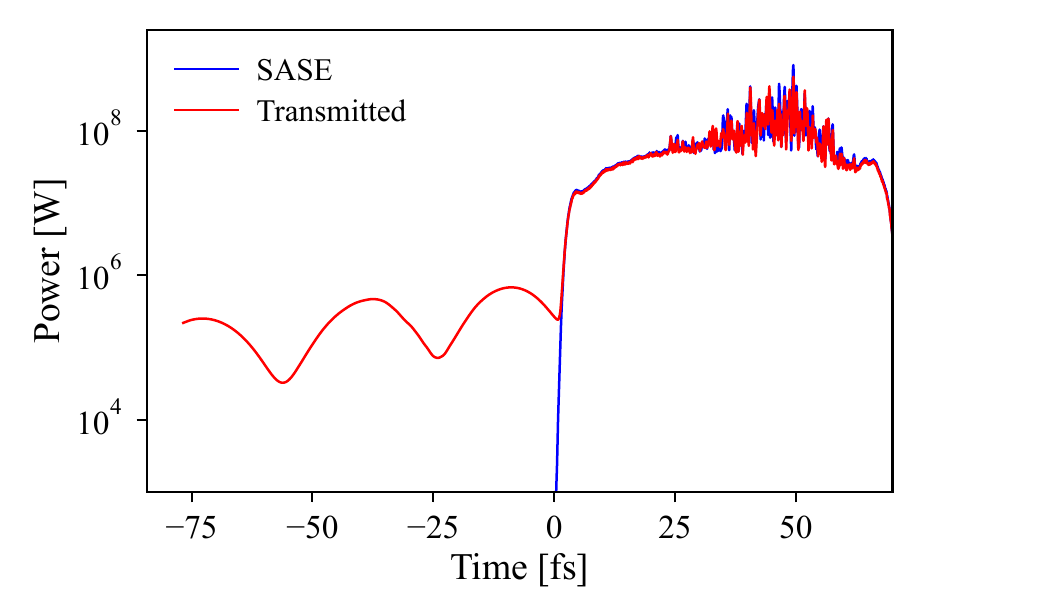}
        \put(0,54){\textbf{(b)}}
    \end{overpic}
\caption{\label{fig:beam_crystal}
(a) Spectra and (b) temporal power profiles of the SASE radiation at the exit of $U_1$ (blue) and the forward-transmitted radiation after the diamond monochromator (red). The inset in (a) resolves the narrow spectral notch introduced by crystal diffraction. The logarithmic power scale in (b) reveals the weak oscillatory wake that provides the seed for downstream amplification.
}
\end{figure}

In the upstream undulator $U_1$, SASE radiation develops from electron shot noise and reaches a peak power of approximately 0.81 GW near 12.4 keV.
The resulting radiation field, with its simulated temporal and spectral structure, is used directly for crystal filtering.
The upstream amplification provides sufficient seed power after filtering without excessively increasing the electron energy spread, a central consideration in hard x-ray self-seeding. 
The monochromator is a diamond crystal with a thickness
of $100~\mu\mathrm{m}$, operated near the (004) Bragg
reflection at $\lambda_0=0.1$ nm. The reference calculation uses a Bragg angle of $34.107^\circ$, including the correction for refraction, and a Darwin energy width of 99.6 meV, which characterizes the crystal response rather than the output spectral line width. The response is calculated with BRIGHT \cite{2019BRIGHTHuang}. As shown in Fig.~\ref{fig:beam_crystal}, the forward-transmitted spectrum contains a narrow notch, and the temporal profile exhibits an oscillatory wake. This delayed component supplies the narrowband seed for downstream amplification \cite{2012TimeLindberg}.

Downstream of $U_1$, the electron beam interacts with a laser of wavelength $\lambda_L=800$ nm in the modulator.
The laser system operates at a repetition rate of 100 kHz with a pulse energy of 1 mJ and a full width at half maximum (FWHM) duration of 100 fs,
corresponding to an average power of 100 W \cite{2019Mecseki,2021Zastrau}. 
Under nominal operating conditions, the laser induces the periodic energy modulation described by Eq.~\eqref{eq:energy_modulation}, with a peak amplitude $\Delta E_m\approx8.8$ MeV.
Placing the modulator downstream of $U_1$  allows the initial SASE radiation to be generated before the strong energy modulation required for temporal slicing is introduced, thereby preserving the efficiency of seed generation.

\begin{figure}[tb]
    \centering

    \begin{overpic}[width=0.8\linewidth]{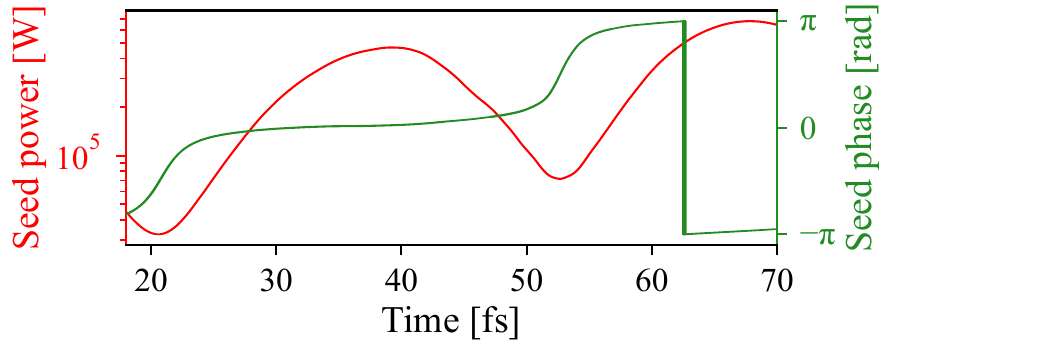}
        \put(-4,35){\textbf{(a)}}

    \end{overpic}

    \par\vspace{0mm}

    \begin{overpic}[width=0.8\linewidth]{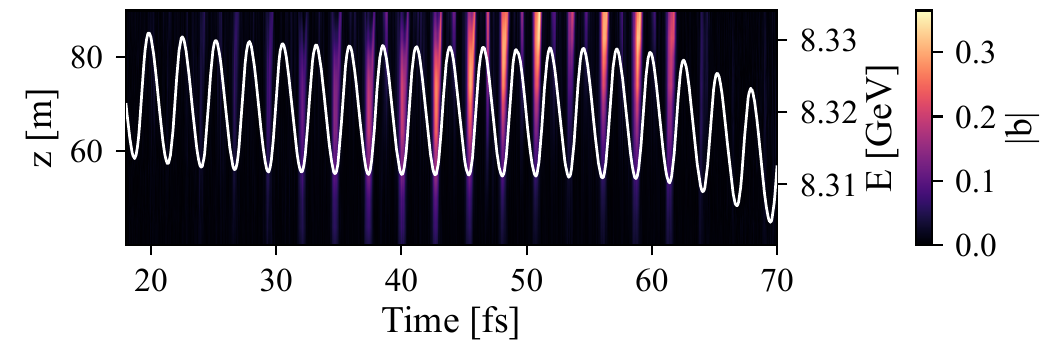}
        \put(-4,35){\textbf{(b)}}
    \end{overpic}

    \begin{overpic}[width=0.8\linewidth]{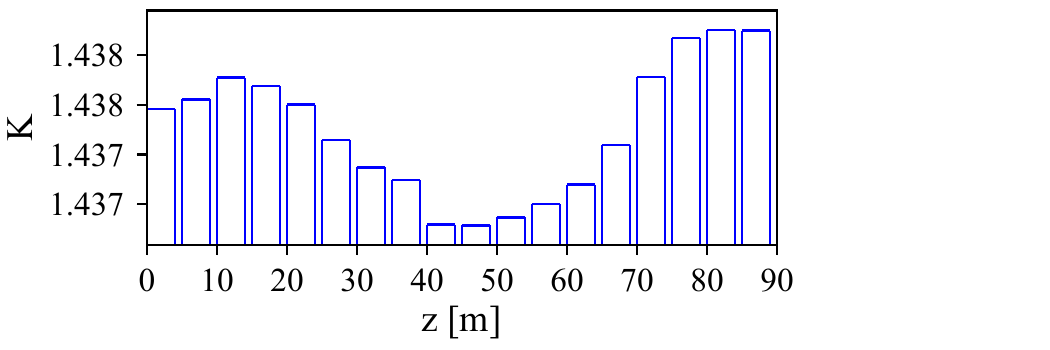}
        \put(-4,35){\textbf{(c)}}
    \end{overpic}

    \caption{
    Simulation results for the radiator $U_2$. (a) Seed power (red) and on-axis temporal phase (green) at the radiator entrance.
    (b) Evolution of the bunching factor magnitude $|b|$ as a function of time $t$ and propagation distance $z$. The white curve shows the slice mean energy at the entrance.
    (c) Undulator parameter $K$ along the radiator. The origin $z=0$ corresponds to the radiator entrance. Panels (a) and (b) span the same time interval, 18--70 fs.}
    \label{fig:beam_modulation}
\end{figure}

The self-seeding chicane has $|R_{56}|=30~\mu\mathrm{m}$ and adds approximately $15~\mu\mathrm{m}$ to the electron path. The timing adjustment also accounts for the upstream modulator,
whose ten periods introduce an additional relative
electron--radiation delay of approximately
$10\lambda_L=8~\mu\mathrm{m}$.
Their combined contribution is therefore approximately $23~\mu\mathrm{m}$, or 76.7 fs, before other transport corrections. The chicane delay selects the region of the crystal wake overlapping the electrons at $U_2$, while orbit correction and beam matching establish transverse overlap. Since the energy modulation is imposed upstream of the chicane, its longitudinal dispersion also introduces a periodic density modulation. For the present parameters, $A\approx0.25$, corresponding to a bunching factor magnitude $|b_1|\approx0.12$ at the laser wavelength when the uncorrelated energy spread is neglected. The relatively small dispersion thus limits the conversion of energy modulation into density modulation, leaving the beam well below the regime of strong local compression.

The modulated electron beam and the crystal-filtered
seed field are then used as inputs to the $U_2$
amplification simulation.
The crystal-filtered seed at the entrance to $U_2$
has a time-averaged power of 0.271 MW.
As shown in Fig.~\ref{fig:beam_modulation}(a), the seed power exhibits a nonuniform temporal profile, while the on-axis phase varies smoothly over much of the overlap region.
Figure~\ref{fig:beam_modulation}(b) shows the evolution of the bunching factor magnitude along the radiator, together with the slice mean energy at its entrance. 
The complex bunching factor is defined as
$b(t,z)=\langle \exp(i\theta_j)\rangle$,
where $\theta_j$ is the ponderomotive phase of the $j$th electron
and the average is taken over electrons within each slice.
The periodic modulation of the slice mean energy changes the local detuning, and the initial undulator parameter $K_1=1.438$ favors amplification in the low-energy regions near the modulation minima. A weak, nonmonotonic taper, as shown in
Fig.~\ref{fig:beam_modulation}(c), adjusts the resonant electron energy along the radiator as the radiation slips forward relative to the electron bunch and encounters successive slices with different mean energies. 
Electrons within the effective resonance acceptance interact strongly with the seed, develop microbunching at the x-ray wavelength, and transfer energy to the radiation field, whereas those in the intervening detuned regions contribute less to amplification. 
Consequently, strong microbunching develops in periodically spaced regions of the electron bunch, with the bunching factor magnitude reaching a maximum of approximately 0.36.

\begin{figure}[tb]
    \centering

    \begin{minipage}[t]{0.48\linewidth}
        \begin{overpic}[width=\linewidth]{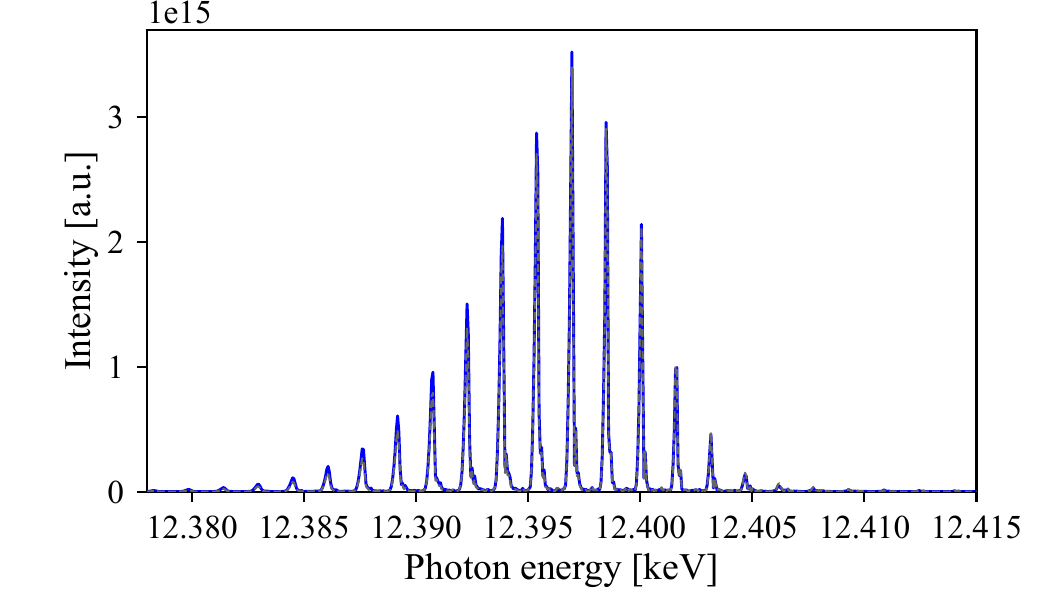}
            \put(-2,54){\textbf{(a)}}
        \end{overpic}
    \end{minipage}%
    \hspace{-1mm}%
    \begin{minipage}[t]{0.48\linewidth}
        \begin{overpic}[width=\linewidth]{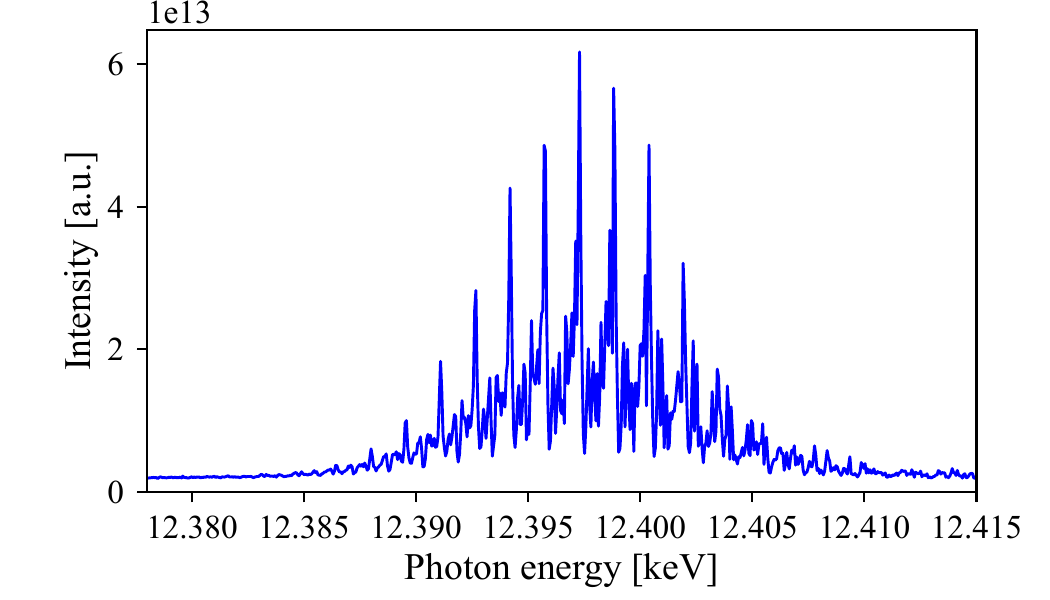}
            \put(-2,54){\textbf{(b)}}
        \end{overpic}
    \end{minipage}

    \par\vspace{0mm}

    \begin{minipage}[t]{0.48\linewidth}
        \begin{overpic}[width=\linewidth]{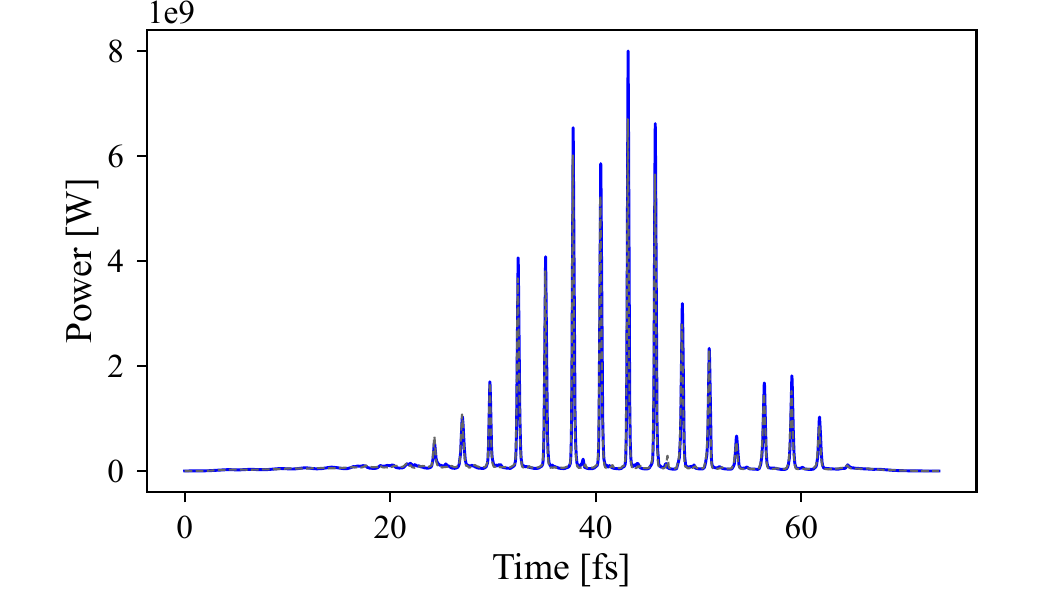}
            \put(-2,54){\textbf{(c)}}
        \end{overpic}
    \end{minipage}%
    \hspace{-1mm}%
    \begin{minipage}[t]{0.48\linewidth}
        \begin{overpic}[width=\linewidth]{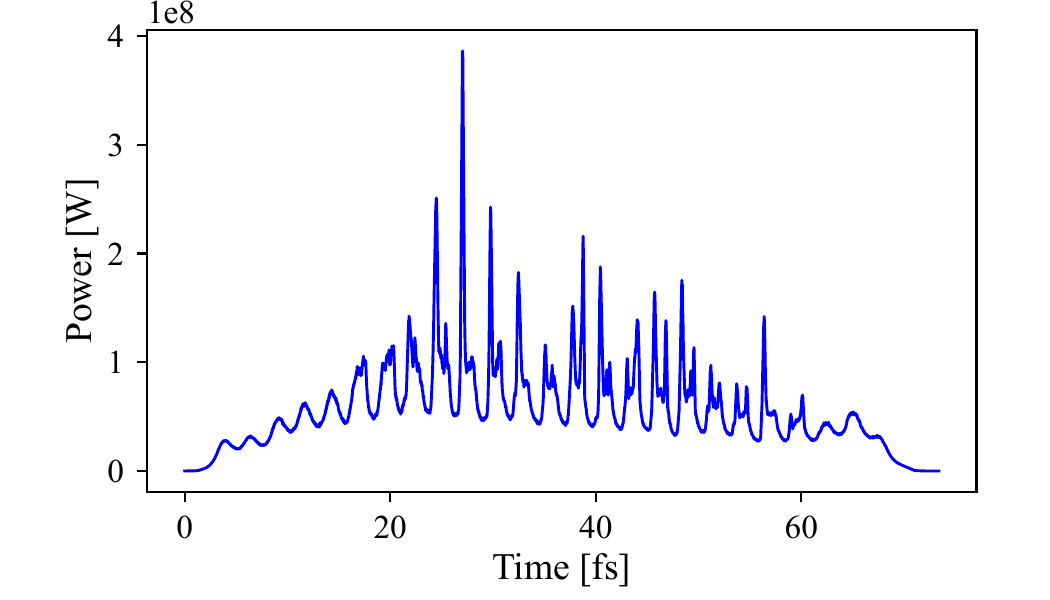}
            \put(-2,54){\textbf{(d)}}
        \end{overpic}
    \end{minipage}

    \caption{\label{fig:seed}
Simulated output at the exit of $U_2$ with (left column)
and without (right column) the crystal-generated x-ray seed. (a), (b) Spectra; (c), (d) temporal power profiles.
The gray dashed curves in (a) and (c) show the results
obtained by moving the laser modulator downstream of
the self-seeding chicane. The unseeded results are obtained by removing the incident x-ray seed from the proposed configuration. All other simulation settings remain unchanged in each comparison.
}
\end{figure}

The resulting radiation exhibits a well-resolved
frequency-comb structure near 12.4 keV and a train
of attosecond pulses, as shown by the solid blue curves
in Fig.~\ref{fig:seed}(a) and (c), respectively.
The mean spectral line spacing and mean temporal pulse
spacing, obtained from the separations between adjacent
peaks, are approximately 1.552 eV and 2.68 fs,
respectively, in good agreement with the theoretical
values $\hbar\omega_L=1.550$ eV and $T_L=2.669$ fs.
The individual pulse durations (FWHM) range from
172 to 299 as, with a mean of 218 as. 
The strongest pulse reaches a peak power of 8.0 GW with a FWHM of 172 as. 
Including quantum diffusion due to spontaneous radiation
in the laser modulator reduces this peak power by
approximately 3.1\%.
The unequal pulse heights may reflect
the nonuniform seed power and longitudinal variations
in the electron beam properties.

\begin{figure}[t]
    \centering

    \begin{overpic}[width=0.75\linewidth]{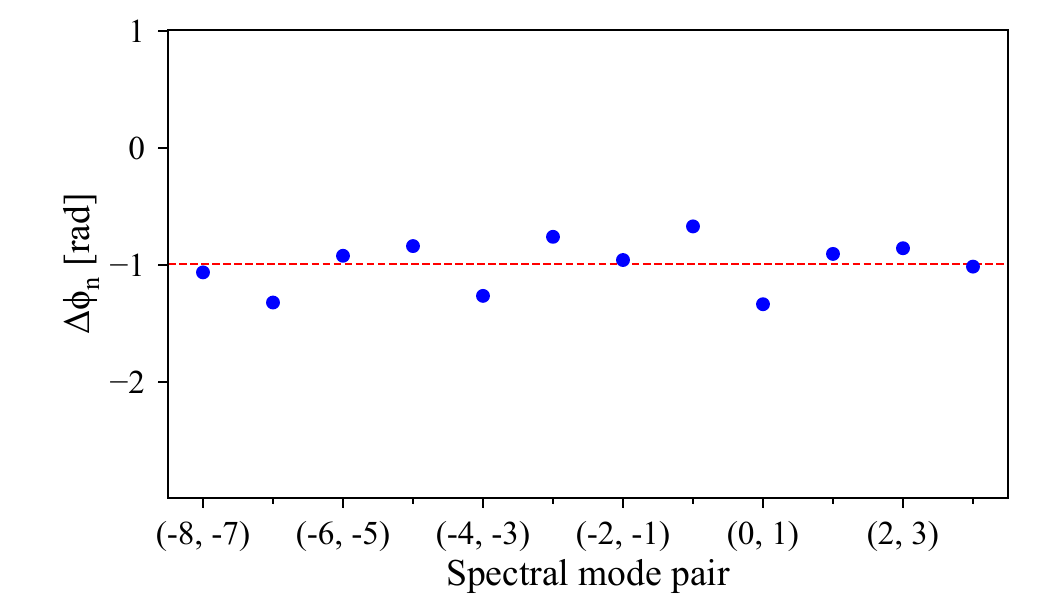}
    \end{overpic}
\caption{\label{fig:spectral_phase}
 Phase differences for adjacent spectral mode pairs $(n,n+1)$ in the seeded case. The red dashed line indicates the circular mean.}
\end{figure}

To further characterize the phase relationships among
the spectral modes \cite{2020SynchronizationHillbrand}, 
we calculate the phase differences between adjacent modes as
\begin{equation}
    \Delta\phi_n =
    \arg\left[
    \widetilde{\mathcal{E}}_{\mathrm{ax}}(\omega_{n+1})
    \widetilde{\mathcal{E}}_{\mathrm{ax}}^{*}(\omega_n)
    \right],
\end{equation}
where $\widetilde{\mathcal{E}}_{\mathrm{ax}}(\omega_n)$
is the Fourier component of the on-axis radiation field
evaluated at the spectral maximum of the $n$th mode. 
The modes are numbered in order of increasing photon
energy, with $n=0$ assigned to the mode closest to
the reference photon energy $\hbar\omega_0\approx12.398$ keV.
As shown in Fig.~\ref{fig:spectral_phase}, the phase differences between adjacent modes for the 13 selected spectral modes cluster around a circular mean of $-0.99$~rad,
with a root-mean-square (rms) angular deviation of
$0.21$~rad about this mean.
The nearly constant intermodal phase differences
indicate an approximately linear spectral phase
as a function of the mode index.

To examine the role of the narrowband seed in the
proposed scheme, the amplification is also simulated
without the incident x-ray seed, using the same
modulated electron beam distribution and radiator
settings.
As shown in Fig.~\ref{fig:seed}(b) and (d), energy-selective amplification
still produces a train of short pulses, whereas
the output power is significantly lower and the
spectral peaks are less distinct.
This behavior is consistent with the lack of
well-defined phase relationships among the pulses
when amplification starts from shot noise rather
than a common coherent seed.

The contribution of the accompanying current modulation
is assessed by placing the laser modulator downstream
of the self-seeding chicane, with all other simulation
parameters unchanged. As shown by the gray dashed curves in Fig.~\ref{fig:seed}(a) and (c), the frequency-comb structure and periodic pulse train are retained, while the peak power decreases from 8.0 GW to 6.7 GW. 
This comparison suggests that energy-selective
amplification of the seed is sufficient for pulse
train formation, while the accompanying current
modulation could contribute to the higher peak power.
Taken together, these simulation results support
mode locking based on periodic energy-selective
amplification of a common narrowband seed.

\section{\label{sec4}Statistical properties}
\begin{figure}[bt]
    \centering

    \begin{overpic}[width=0.8\linewidth]{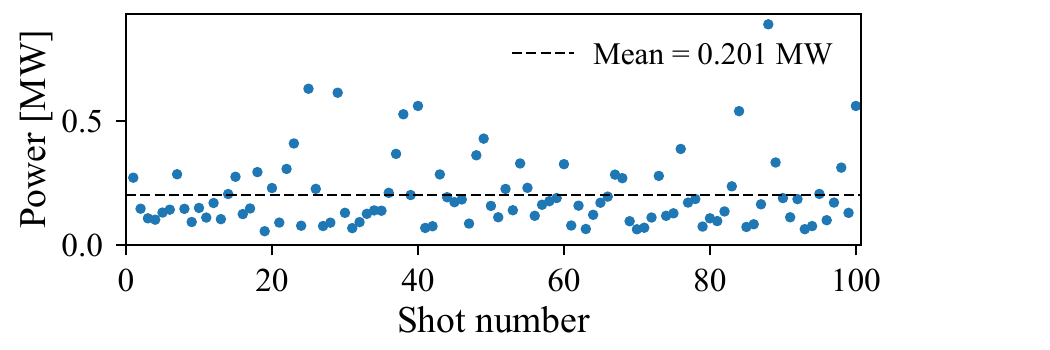}
        \put(0,35){\textbf{(a)}}

    \end{overpic}

    \par\vspace{0mm}

    \begin{overpic}[width=0.8\linewidth]{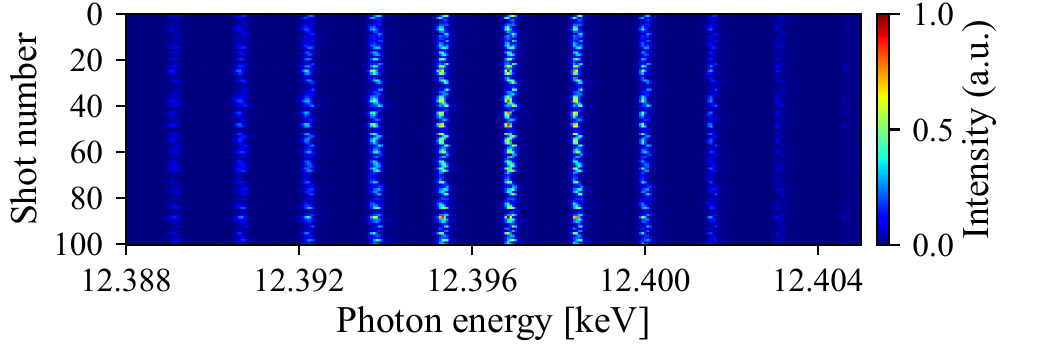}
        \put(0,35){\textbf{(b)}}
    \end{overpic}
    \par\vspace{0mm}
    \begin{overpic}[width=0.8\linewidth]{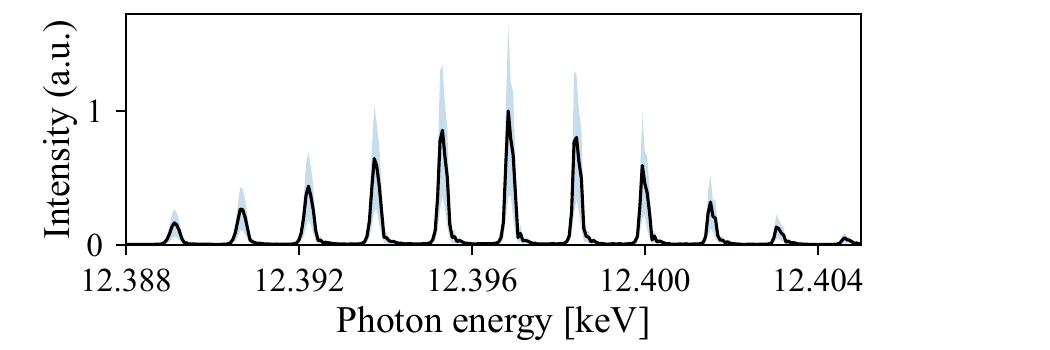}
        \put(0,35){\textbf{(c)}}
    \end{overpic}
    \par\vspace{0mm}
    \begin{overpic}[width=0.8\linewidth]{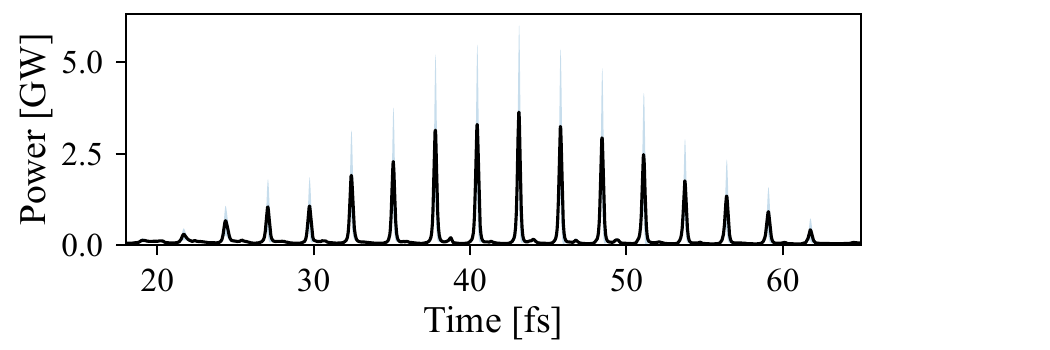}
        \put(0,35){\textbf{(d)}}
    \end{overpic}

    \caption{
   Statistical analysis of 100 independent simulations of the initial shot noise at fixed macroscopic electron beam and machine parameters. (a) Time-averaged seed power at the entrance to $U_2$; the dashed line indicates the mean. (b) Individual output spectra on a common photon energy grid, normalized by the global maximum intensity over all 100 spectra within the displayed energy range. (c) Arithmetic mean of the output spectra on their original energy grid. Both the mean and the standard deviation are normalized to the peak of the mean spectrum. (d) Arithmetic mean of the temporal power profiles on their original time grid. In (c) and (d), the black curves indicate the means, and the shaded bands extend one shot-to-shot standard deviation above and below the respective means.}
    \label{fig:multishot}
\end{figure}

The statistical properties of the output radiation are evaluated using 100 independent simulations of the initial electron shot noise.
The initial macroscopic electron beam distribution, crystal parameters, modulation laser parameters, and magnetic settings remain unchanged. For each shot, the SASE radiation generated in $U_1$ is propagated through the crystal, and the resulting seed field and corresponding electron distribution are used in the downstream calculation. This ensemble isolates the influence of intrinsic SASE startup fluctuations from that of machine parameter variations.

For each shot, the seed power at the entrance to $U_2$ is averaged over a fixed time window. As shown in Fig.~\ref{fig:multishot}(a), the mean seed power over 100 shots is 0.201 MW with a relative rms fluctuation of 72.3\%.
Despite these substantial seed power fluctuations, all 11 comb teeth remain well resolved in each of the 100 shots, appearing as nearly vertical bands in Fig.~\ref{fig:multishot}(b). 
The peaks of the ensemble-averaged spectrum serve as references for matching the corresponding peaks in each of the 100 single-shot spectra. Peak positions are extracted directly from local maxima on the discrete photon energy grid.
The rms deviation of the line positions from their respective mean values is 57 meV, comparable to the energy grid spacing of 56 meV. 
Within the plotted energy range, the spectral centroid exhibits an rms fluctuation of 300 meV, approximately five times that of the spectral
line positions. This larger fluctuation is consistent with shot-to-shot variations in the relative intensities of the spectral lines. 
For each shot, the mean spacing is calculated by averaging the separations between the ten adjacent spectral peak pairs. Across the 100 shots, this quantity has a mean of 1.553 eV and an rms fluctuation of 6.6 meV (0.43\%).

The spectral lines remain well resolved in the spectrum averaged over 100 shots, as shown in Fig.~\ref{fig:multishot}(c). For each adjacent peak pair, the peak-to-valley contrast is defined as
\begin{equation}
 C=\frac{H-V}{H+V},
\end{equation}
where $H$ is the arithmetic mean of the two peak intensities and $V$ is the minimum intensity between them. The contrast is averaged over the ten adjacent peak pairs in each spectrum. Applying this procedure to the ensemble-averaged spectrum yields a contrast of 0.974, whereas the arithmetic mean of the 100 single-shot contrasts is 0.983.
The periodic pulse train is also retained in the ensemble-averaged temporal power profile, as shown in Fig.~\ref{fig:multishot}(d). The averaged temporal profile reaches a peak power of 3.64 GW, with a mean pulse spacing of 2.667 fs. The spectral and temporal spacings agree closely with $\hbar\omega_L$ and $T_L$, respectively.
These results indicate the reproducibility of the frequency-comb structure and temporal periodicity despite substantial intrinsic SASE startup fluctuations. Machine parameter fluctuations are outside the scope of this analysis.

\section{\label{sec5}Conclusions and outlook}

We have investigated a self-seeded FEL scheme for generating mode-locked hard x-ray pulse trains through periodic energy-selective amplification.
Placing the laser modulator between the upstream undulator and the self-seeding chicane separates the generation of SASE radiation from periodic gain control. 
The energy dependence of the FEL resonance allows the narrowband seed to be selectively amplified in regularly spaced electron slices without relying on pronounced current spikes or repeated electron delays in the final radiator.
Adjusting the undulator parameter during radiation slippage extends the effective amplification beyond the initially selected slices.

Three-dimensional time-dependent simulations based on SHINE
beam parameters confirm the feasibility of the proposed scheme.
A train of attosecond pulses is obtained near 12.4 keV,
with the strongest pulse reaching a peak power of 8.0 GW
and a FWHM of 172 as. The mean temporal spacing of 2.68 fs and spectral line spacing of 1.552 eV are close to the period and photon energy of the 800 nm modulation laser, respectively. 
The intermodal phase analysis and comparison with unseeded
amplification support the role of a common coherent seed
in providing a phase reference for the amplified pulses.
The comparison of different modulator positions indicates
that energy-selective amplification of the seed is the
primary mechanism for pulse train formation, while the
accompanying current modulation could enhance the peak power.
In 100 independent simulations of shot noise,
the mean spectral line spacing is 1.553 eV with a relative rms fluctuation of 0.43\%.
The ensemble-averaged temporal power profile retains a periodic pulse train with a mean pulse spacing of 2.667 fs and a peak power of 3.64 GW. These results indicate the reproducibility of the
frequency-comb structure and temporal periodicity despite a relative rms seed power fluctuation of 72.3\%.

In principle, the central photon energy can be tuned through the crystal Bragg condition and corresponding undulator settings, while the modulation laser wavelength controls the characteristic pulse and spectral line spacings. 
The modulation amplitude and initial radiator detuning provide additional control over the extent of the initially resonant slices. Amplification near the modulation maxima \cite{2025OrbitTu} may also be possible with a higher initial $K$ and an appropriate taper.
The proposed scheme provides an alternative route to hard x-ray mode locking without relying on large harmonic upconversion factors. Its compatibility with self-seeding configurations opens a path toward high-power hard x-ray frequency combs \cite{2026HighXu}. Such radiation sources offer new opportunities for high-resolution coherent spectroscopy, time-domain interferometry, and investigations of ultrafast electronic dynamics.

\begin{acknowledgments}
The authors thank Chenzhi Xu for helpful discussions. This work was supported by the National Natural Science Foundation of China (12125508, 12541503, 12575162, 12605262, 12175058), the National Science Fund of Hunan Province for Distinguished Young Scholars No. 2024JJ2009, the National Key Research and Development Program of China (2024YFA1612104, 2024YFA1612201), the CAS Project for Young Scientists in Basic Research (YSBR-042), the Shanghai Municipal Commission of Science and Technology (26140780400, 26DZ2220200), and the China Postdoctoral Science Foundation (2025M770914).

\end{acknowledgments}

\raggedbottom

\bibliography{manuscript}

\end{document}